\documentclass[lettersize,journal]{IEEEtran}
\usepackage{amsmath,amsfonts}
\usepackage{algorithmic}
\usepackage{algorithm}
\usepackage{array}
\usepackage[caption=false,font=normalsize,labelfont=sf,textfont=sf]{subfig}
\usepackage{textcomp}
\usepackage{stfloats}
\usepackage{url}
\usepackage{verbatim}
\usepackage{graphicx}
\usepackage{cite}
\usepackage{siunitx}
\newcommand{\mm}[1]{{\SI{#1}{mm}}}

\newcommand{\kbps}[1]{{\SI{#1}{kbps}}}
\newcommand{\Mbps}[1]{{\SI{#1}{Mbps}}}

\newcommand{\MHz}[1]{{\SI{#1}{MHz}}}

\newcommand{\uH}[1]{{\SI{#1}{\micro H}}}
\newcommand{\mW}[1]{{\SI{#1}{mW}}}
\newcommand{\W}[1]{{\SI{#1}{W}}}
\newcommand{\mA}[1]{{\SI{#1}{mA}}}
\newcommand{\A}[1]{{\SI{#1}{A}}}

\newcommand{\ohm}[1]{{\SI{#1}{\Omega}}}
\newcommand{\C}[1]{{\SI{#1}{\degreeCelsius}}}

\newcommand{\fref}[1]{\figurename~\ref{#1}}
\newcommand{\tref}[1]{\tablename~\ref{#1}}

\begin{document}
\title{Inductively Coupled Hinges for Wireless Power and Communication Between Frames of Smart-Glasses}

\author{Ken Takaki, Takuya Sasatani,~\IEEEmembership{Member,~IEEE,} Takeshi Naemura,~\IEEEmembership{Member,~IEEE,} and Yoshihiro Kawahara,~\IEEEmembership{Member,~IEEE}
\thanks{\copyright~2026 IEEE. Personal use of this material is permitted. Permission from IEEE must be obtained for all other uses, in any current or future media, including reprinting/republishing this material for advertising or promotional purposes, creating new collective works, for resale or redistribution to servers or lists, or reuse of any copyrighted component of this work in other works.}
\thanks{This is the authors' accepted manuscript of an article published in IEEE Journal of Radio Frequency Identification, vol. 10, pp. 1054--1060, 2026, doi: 10.1109/JRFID.2026.3754569.}
\thanks{This work was supported by JST ERATO Grant Number JPMJER1501.}
\thanks{The authors are with the University of Tokyo, Tokyo, Japan.}%
}

\markboth{Accepted manuscript. Published in IEEE Journal of Radio Frequency Identification, vol.~10, pp.~1054--1060, 2026}%
{Takaki \MakeLowercase{\textit{et al.}}: Inductively Coupled Hinges for Wireless Power and Communication Between Frames of Smart-Glasses}

\maketitle

\begin{abstract}
Smart glasses that embed sensors and speakers into an everyday form factor promise seamless human-computer interaction.
To make eyeglasses smart while preserving the portability of conventional glasses, the frame components must remain foldable via hinges, with electronics embedded in each frame, which in turn requires power delivery and data communication between them.
Consequently, the interconnecting wires must be routed through the hinges, which becomes a critical barrier to jointly achieving aesthetics, waterproofing, and mechanical durability.
To eliminate this barrier, we replace the hinge wiring with a pair of inductively coupled coils placed adjacent to the hinge, wirelessly bridging both power and communication between the frames.
We independently demonstrate that the proposed link, operating in the 13.56~MHz band, achieves a DC-to-DC power transfer efficiency of 66\% and safely delivers at least 1~W to the receiver, and an NFC data link of 1.695~Mbps can be established.
These results indicate that a single inductive hinge coupling meets both the power budget of smart glasses and the throughput required by audio-class applications, opening a design space that the wires do not have to be routed through the hinge.
\end{abstract}

\begin{IEEEkeywords}
Smart glasses, Wireless power transmission, Wireless communication
\end{IEEEkeywords}

\section{Introduction}
\label{sec:introduction}

Smart glasses integrate displays, sensors, audio devices, and computing components into eyewear, enabling continuous interaction with computers and AI~\cite{Nakuo2016-sp, Lee2018-ip}.
These interactions involve different locations around the head, with displays and visual sensors near the eyes and audio devices near the ears, while batteries and processors must fit within the limited volume of the frame.
Distributing components across the rim and temples can therefore place the electronics in the required positions while maintaining a compact form factor.
Preserving the foldability of ordinary glasses, however, requires power and data to cross the movable hinge without compromising appearance, mechanical durability, or water resistance.
Existing designs address this interconnection problem by routing a narrow wiring through the hinge, dividing the frames into independently powered wireless modules, or concentrating the electronics in one side of the frame~\cite{Even-Realities2026-kx, Zungle_Inc2020-iy, Kothari2019-ax}.
These approaches respectively complicate compact and water-resistant hinge design, require multiple power sources, or constrain component placement and increase device bulkiness.

Wireless power and data transfer across movable joints has been investigated for robotic and industrial systems~\cite{Zhang2018-bp, Houran2021-hb, Zhu2020-tc, Papastergiou2007-ec, Trevisan2014-ky}.
Near-field links have also been explored for transferring power and data from remote readers to wearable or implanted devices~\cite{Kim2020-pm, Di-Rienzo2020-py, Bouklachi2020-er, Ahmed2019-pg, Hanif2022-pq, Iqbal2024-vo, Iqbal2022-mm}, as well as between components within wearable systems~\cite{Lin2015-gd, Lin2020-mm}.
However, these studies do not address the combined requirements of
transferring power and data between smart-glass frames within the approximately \SI{1}{cm} form factor imposed by an eyewear hinge.
Our previous work designed an inductively coupled coil pair under the dimensional constraints of the hinge-adjacent rim and temple regions of the commercially available eyeglass frame and used vector-network-analyzer measurements to estimate its maximum AC-to-AC power transfer efficiency and theoretical communication capacity~\cite{Takaki2020-mn, Boston_Club_Co_Ltd2014-wz}.

\begin{figure}[t!]
  \begin{center}
    \begin{tabular}{c}
       \includegraphics[width=0.9\linewidth]{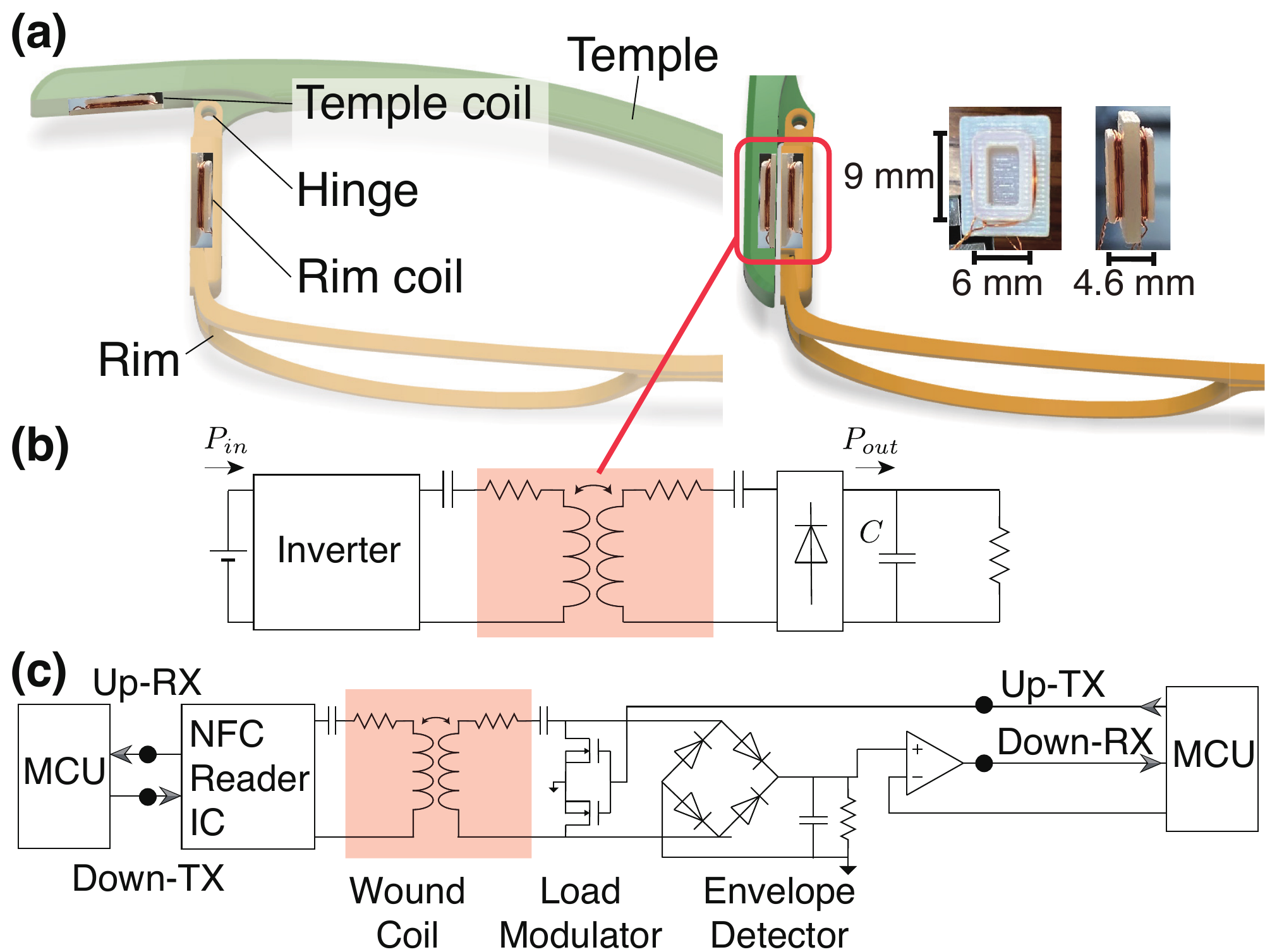}
     \end{tabular}
    \caption{
    (a) Wireless power transfer and communication between the temple and rim frame of smart glasses are achieved by the embedded coils only when the glasses are unfolded.
    (b) The circuit diagram of the system used to measure the DC-to-DC power transfer efficiency of the coil.
    (c) The circuit diagram of our NFC communication system.
    }
    \label{fig:glasses}
    \end{center}
\end{figure}

Representative sensing, audio, display, and on-device processing workloads consume tens to hundreds of milliwatts, whereas camera-intensive operation can require several watts~\cite{Mayberry2014-sl, Moosmann2025-vn, Olwal2020-xs, LiKamWa2014-ve}.
Likewise, sensor and audio streams require hundreds of kilobits per second, whereas high-resolution video requires substantially greater throughput~\cite{Kapp2021-uc, Lohr2023-pi, Engel2023-cm, Kunz2003-mi, Virginia-Commonwealth-University2010-dw}.
We therefore target power transfer on the order of \W{1} and communication on the order of \Mbps{1}, covering the sensor-, audio-, and display-oriented smart-glass workloads considered in this work.

This work provides an end-to-end feasibility evaluation of whether the form-factor-constrained hinge link can meet these targets using practical power-transfer and communication circuits.
The evaluated coil pair retains the dimensions designed under the hinge-adjacent rim and temple constraints of the regular eyeglass frame~\cite{Boston_Club_Co_Ltd2014-wz} and operates in the
\SI{13.56}{MHz} industrial, scientific, and medical~(ISM) band.
We measure a maximum DC-to-DC power transfer efficiency of \SI{66}{\percent} while delivering \W{1}, and Specific Absorption Rate (SAR) simulations and coil temperature-rise measurements show that at least \W{1} can be delivered within the evaluated safety limits.
Using an off-the-shelf NFC reader IC together with load-modulation and envelope-detection circuits, we further demonstrate uplink and downlink communication at \kbps{1695} and quantify the communication-circuit power consumption as a function of data rate.
These results establish the feasibility of watt-level power transfer and megabit-per-second communication, each evaluated individually, using an inductive link dimensioned for the hinge-adjacent regions of a conventional eyeglass frame.
\tref{tab:comparison} summarizes the evaluations newly conducted in this work relative to our previous work~\cite{Takaki2020-mn}.

\begin{table}[t]
  \centering
  \caption{Comparison between our previous work and this work.}
  \label{tab:comparison}
  \begin{tabular}{lcc}
  \hline
                                  & Previous work~\cite{Takaki2020-mn} & This work \\ \hline
  Coil design                     & Proposed                 &            \\
  AC-to-AC efficiency             & \checkmark               & \checkmark \\
  DC-to-DC efficiency             &                          & \checkmark  \\
  Load and misalignment analysis  &                          & \checkmark  \\
  Loss breakdown                  &                          & \checkmark  \\
  Measured data rate              &                          & \checkmark  \\
  Communication power             &                          & \checkmark  \\
  SAR                             &                          & \checkmark  \\
  Temperature rise                &                          & \checkmark  \\ \hline
  \end{tabular}
\end{table}

\section{System design}
First, we consider how to arrange the coils.
A straightforward option is to wind the coils concentrically with the rotational axis of the hinge.
However, improving the AC-to-AC power transfer efficiency requires increasing the coil inductance, which in turn necessitates a larger coil.
A larger coil diameter would enlarge the hinge and compromise the aesthetic appeal of the eyewear.
To address this, we note that power and data transmission are unnecessary when the glasses are folded, as illustrated on the left side of \fref{fig:glasses}~(a).
Therefore, we embed the coils in the portions of the temple and rim adjacent to the hinge, orienting them perpendicular to the hinge's rotational axis.

We designed the coils to fit inside a normal pair of glasses: JN-466 glasses from Boston Club~\cite{Boston_Club_Co_Ltd2014-wz}.
As a result, the outer dimensions of the coil became \SI{11}{mm} in width, \SI{8}{mm} in depth, and \SI{1.5}{mm} in height.
The coil core was fabricated on a Stratasys Objet260 Connex3 3D printer using VeroWhite Plus RGD 835, a material similar to those used in eyeglass frames.
A polyurethane-coated copper wire of \SI{0.2}{mm} diameter was then wound around the core for 10 turns, yielding a weight of \SI{0.4}{g} per coil.
To resonate the coils at \SI{13.56}{MHz}, which lies within the ISM band commonly used for NFC, a capacitor was connected in series.
The resulting coil inductance was \uH{1.6}, the coil resistance was 2.7~$\Omega$, the coil Q-factor was 38, and the resonance capacitance was \SI{82}{pF}.

\section{Performance Evaluation}
\label{sec:perf}
\subsection{AC-to-AC Power Transfer Efficiency}
\label{subsubsec:efficiency:coilbobin}
\begin{figure}[t]
    \centering
    \includegraphics[width=0.8\linewidth]{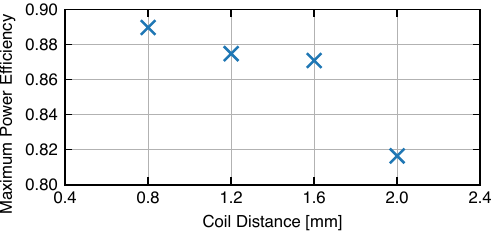}
    \caption{Maximum AC-AC power efficiency of our coil depending on the distance between the coils, calculated by the measured S-parameters. The same result was presented in~\cite{Takaki2020-mn}.}%
    \label{fig:acaceff}
  \end{figure}

To investigate the transmission characteristics between the source and RX coils, we measured the S-parameters using a vector network analyzer~(VNA) while varying the distance between the coils from \SI{0.8}{mm} to \SI{2.0}{mm}.
The characteristic impedance for the S-parameter measurement was set to 50~$\Omega$, and the efficiency was taken as that at the optimal load, under the assumption that optimal load control will be employed\cite{Hata2016-yc}.
The power transfer efficiency as a function of the coil-to-coil distance is shown in \fref{fig:acaceff}.
Because a typical wall thickness of wearable devices is \SI{0.8}{mm}, as shown in \tref{tab:wallthickness}, and the coils will be embedded inside the glasses frame, we assume a coil-to-coil distance of \SI{1.6}{mm}.
Under this condition, the AC-to-AC power transfer efficiency is \SI{87}{\percent}.
Hereafter, we measure the coil shown in \fref{fig:glasses}~(a), which is a coil pair with a distance of \SI{1.6}{mm} between them.

\begin{table}[]
\centering
\caption{Measured wall thickness of wearable devices.}
\begin{tabular}{ll}
\hline
Product name                       & Wall thickness   \\
\hline
Zungle Panther (Smart glass)       & 0.8 -- 1.0 mm    \\
Vocalskull Alien 5 (Smart glass)   & 0.7 -- 1.1 mm    \\
Xperia Ear duo (Open-ear earphone) & 0.8 mm           \\
ATH-CKS330XBT (Wireless earphone)  & 0.7 mm         \\ \hline
\label{tab:wallthickness}
\end{tabular}
\end{table}

\subsection{DC-to-DC Power Transfer Efficiency}

  \begin{figure}[t]
    \centering
    \includegraphics[width=\linewidth]{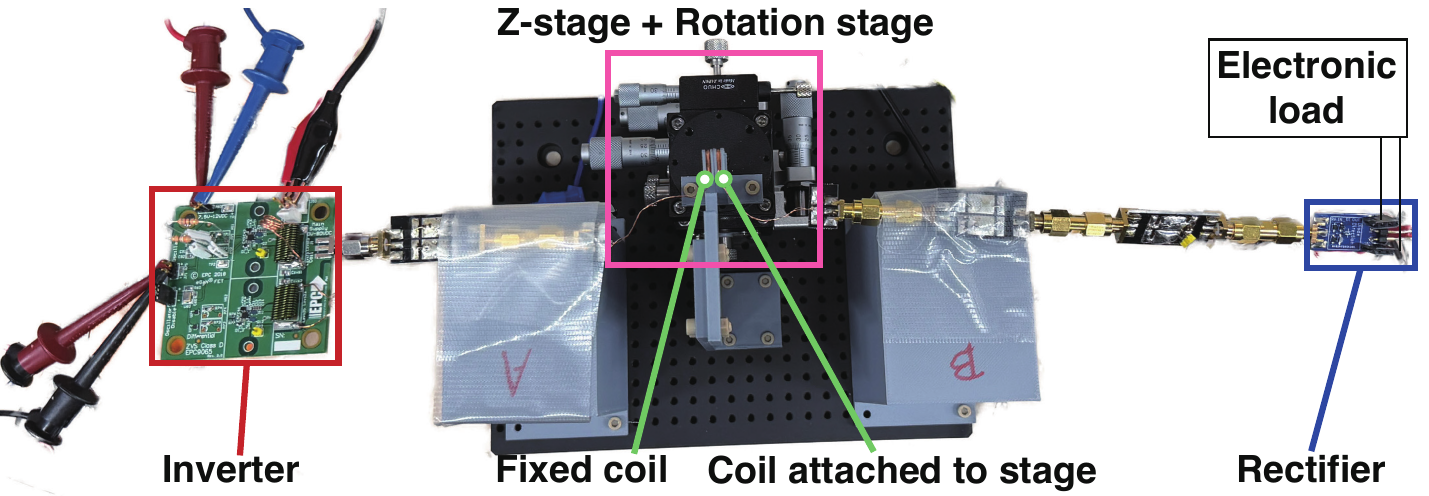}
    \caption{Fixture for measuring the DC-to-DC power transfer efficiency with coil misalignment.}%
    \label{fig:fixture}
  \end{figure}

We measured the DC-to-DC power transfer efficiency at a coil-to-coil distance of \mm{1.6} with the circuit diagram shown in \fref{fig:glasses}~(b).
A \MHz{13.56} signal was supplied to the EPC9065 development board from Efficient Power Conversion and fed to the coil.
We changed the Zero Voltage Switching (ZVS) tank inductor value to achieve ZVS, setting it to 130~nH.
On the opposite side of the coil, we connected a full-bridge rectifier based on the Nexperia PMEG2005BELD Schottky diode.
A Keithley 2450 SourceMeter configured as a constant-current sink was connected to the rectifier output as an electronic load.
The coils were mounted on the fixture shown in \fref{fig:fixture}, where one coil is fixed and the other is attached to a Z stage and a rotation stage to emulate misalignment of the hinge.

\subsubsection{Load dependency}

\begin{figure}[t]
    \centering
    \includegraphics[width=0.8\linewidth]{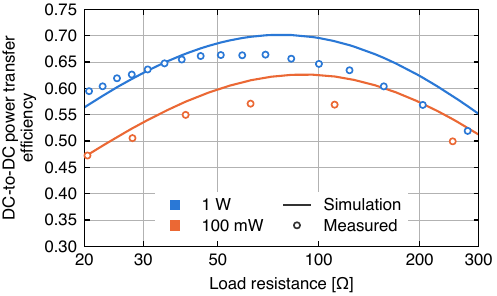}
    \caption{DC-to-DC power transfer efficiency as a function of the load resistance when the load receives \mW{100} and \W{1}.}%
    \label{fig:loadeff}
  \end{figure}

Our analysis begins with the dependency of the DC-to-DC power transfer efficiency on the load resistance.
Because the electronic load operates only as a constant-current sink, we swept the sink current from \mA{20} to \mA{70} for a load power of \mW{100} and from \mA{60} to \mA{220} for a load power of \W{1}, both in \mA{10} steps.
At each step, we manually adjusted the inverter supply voltage so the load received the target power, and we calculated the load resistance from the sink current and the voltage measured at the electronic load.
As shown in \fref{fig:loadeff}, the DC-to-DC efficiency reaches its maximum of \SI{57}{\percent} at \ohm{62.6} for \mW{100} and \SI{66}{\percent} at \ohm{69.4} for \W{1}, corresponding to sink currents of \mA{40} and \mA{120}, respectively.
For \W{1}, efficiency remains above \SI{60}{\percent} over a load range of approximately \ohm{22} to \ohm{160}, suggesting the link tolerates moderate load variations in the receiver electronics without dedicated optimal load control.

\subsubsection{Power loss breakdown}
\begin{figure}[t]
    \centering
    \includegraphics[width=0.8\linewidth]{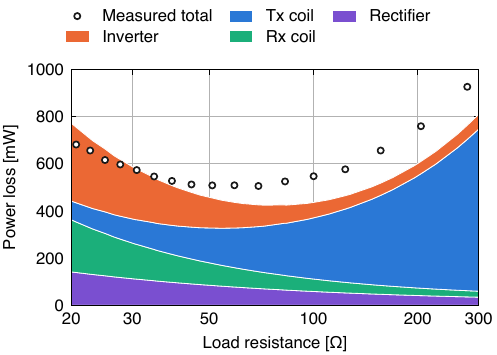}
    \caption{Simulated breakdown of the power loss for each component when 1~W is consumed at the load with varying load resistance, with the measured total power loss (markers).}%
    \label{fig:breakdown}
  \end{figure}

To identify the contribution of each component to the total loss, we performed a circuit simulation based on SPICE models.
We modeled the inverter based on the schematic of the EPC9065 development board.
Then, we modeled each coil as an inductor with parasitic resistance and capacitance, along with the series resonant capacitor.
We used the actual resonant capacitor value and fitted the coil-equivalent-circuit parameters to the S-parameters measured from \MHz{12} to \MHz{15}.
We modeled the rectifier using the SPICE model of the PMEG2005BELD.
The solid curves in \fref{fig:loadeff} show the simulated DC-to-DC power transfer efficiency.
The simulated efficiency reaches its maximum of \SI{63}{\percent} at \ohm{90} for a load power of \mW{100} and \SI{70}{\percent} at \ohm{77} for \W{1}.
\fref{fig:breakdown} shows the simulated loss breakdown among the components at a load power of \W{1}, together with the measured total loss indicated by markers.
At \ohm{77}, where the simulated efficiency reaches its maximum, the source coil accounts for \SI{48.9}{\percent} of the total loss, followed by the inverter at \SI{19.5}{\percent}, the rectifier at \SI{15.9}{\percent}, and the RX coil at \SI{15.4}{\percent}.

\subsubsection{Hinge vertical misalignment dependency}

\begin{figure}[t]
    \centering
    \includegraphics[width=\linewidth]{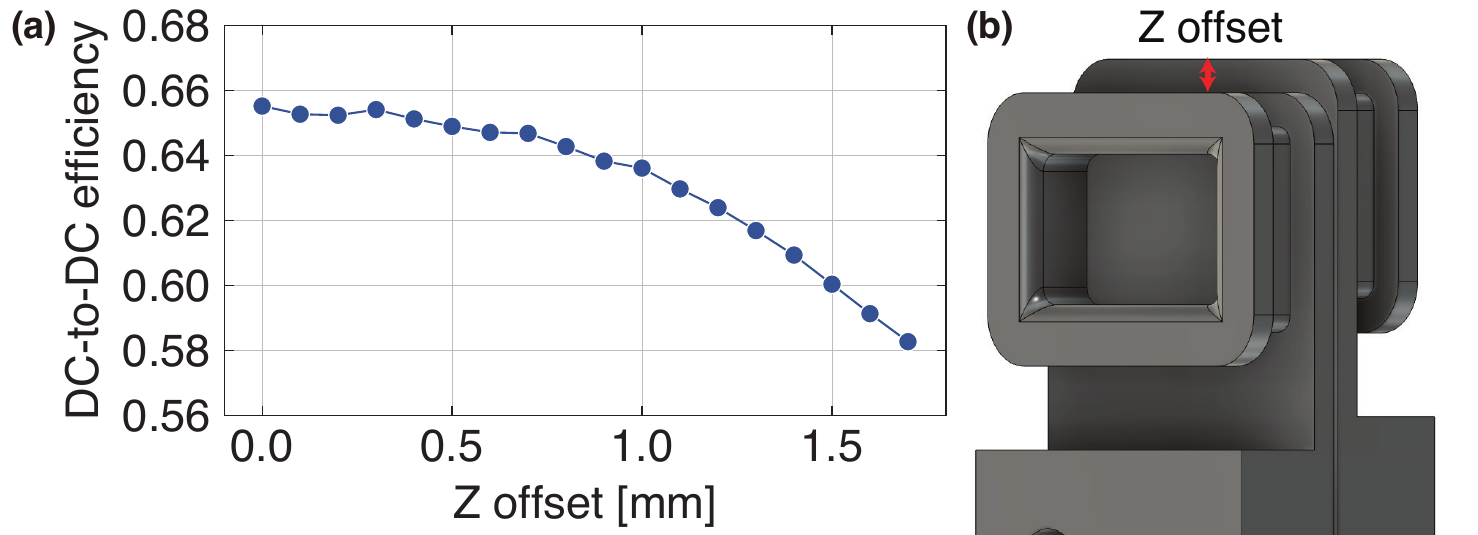}
    \caption{(a) DC-to-DC power transfer efficiency as a function of the Z offset (b), the vertical displacement of the coils along the hinge axis that emulates a loosened hinge screw.}%
    \label{fig:zeff}
  \end{figure}

Next, we investigated how misalignment of the coils affects the DC-to-DC power transfer efficiency.
We first emulated a loosened hinge screw, which displaces the coils relative to each other along the hinge axis, by introducing a vertical offset, hereafter referred to as the `Z offset', with the Z stage, as shown in \fref{fig:zeff} (b).
The sink current of the electronic load was fixed at \mA{120}, the condition that maximized the efficiency at a load power of \W{1}.
As shown in \fref{fig:zeff} (a), the efficiency decreases by only approximately 2 percentage points for a Z offset within \mm{1}, and falls to approximately \SI{58}{\percent} at \mm{1.7}.
This weak sensitivity is expected because the Z offset remains small compared with the \mm{11} $\times$ \mm{8} coil footprint, so the overlap between the coils, and thus the coupling coefficient, is largely preserved.

\subsubsection{Hinge rotation misalignment dependency}

\begin{figure}[t]
    \centering
    \includegraphics[width=\linewidth]{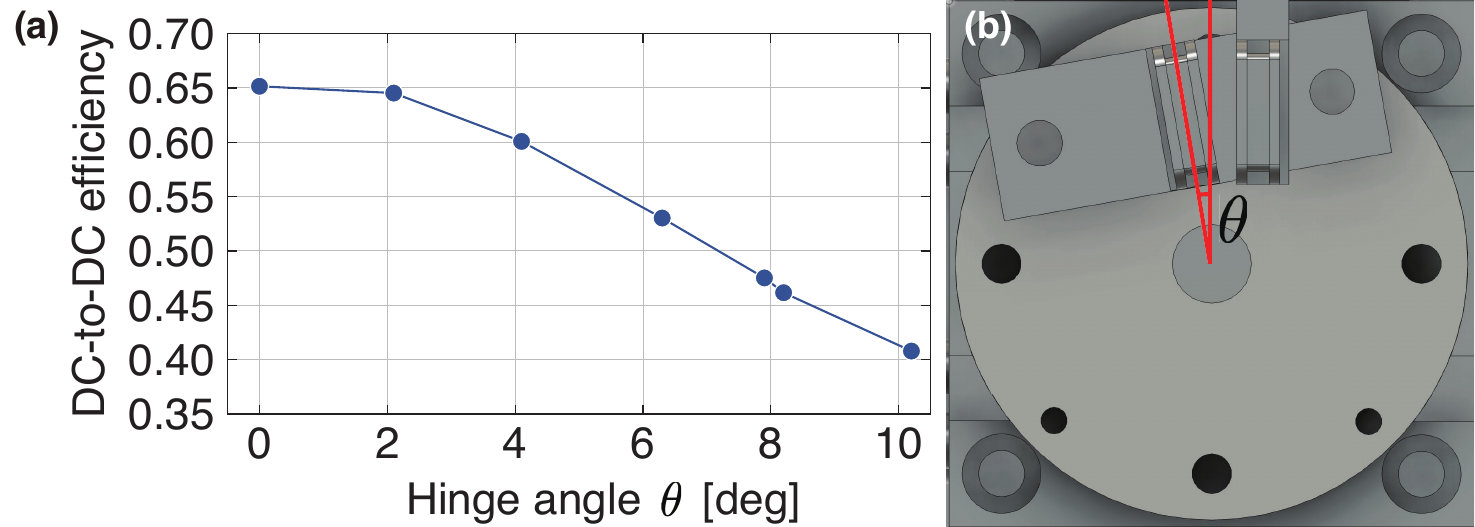}
    \caption{(a) DC-to-DC power transfer efficiency as a function of the hinge angle $\theta$ (b), defined as the deviation from the fully unfolded position.}%
    \label{fig:thetaeff}
  \end{figure}

We then emulated a hinge that is not fully unfolded by rotating one coil with the rotation stage, where the hinge angle $\theta$ is defined as the deviation from the fully unfolded position, as shown in \fref{fig:thetaeff} (b).
We again fixed the sink current at \mA{120}.
\fref{fig:thetaeff} (a) shows the DC-to-DC power transfer efficiency depending on the hinge angle.
At a hinge angle of approximately $2^\circ$, the efficiency is \SI{65}{\percent}, nearly unchanged from the fully unfolded position, whereas it decreases to \SI{41}{\percent} at approximately $10^\circ$.
Unlike the Z offset, which slides the coils parallel to each other, rotation both separates and tilts the coils, reducing the coupling coefficient more rapidly.
These results suggest that the hinge should hold the temple within approximately $2^\circ$ of the fully unfolded position, a tolerance that the hinge's mechanical stop should be designed to maintain.

\subsection{Communication Speed}

\begin{figure}[t!]
  \begin{center}
      \begin{tabular}{c}
          \centering
          \includegraphics[width=\linewidth]{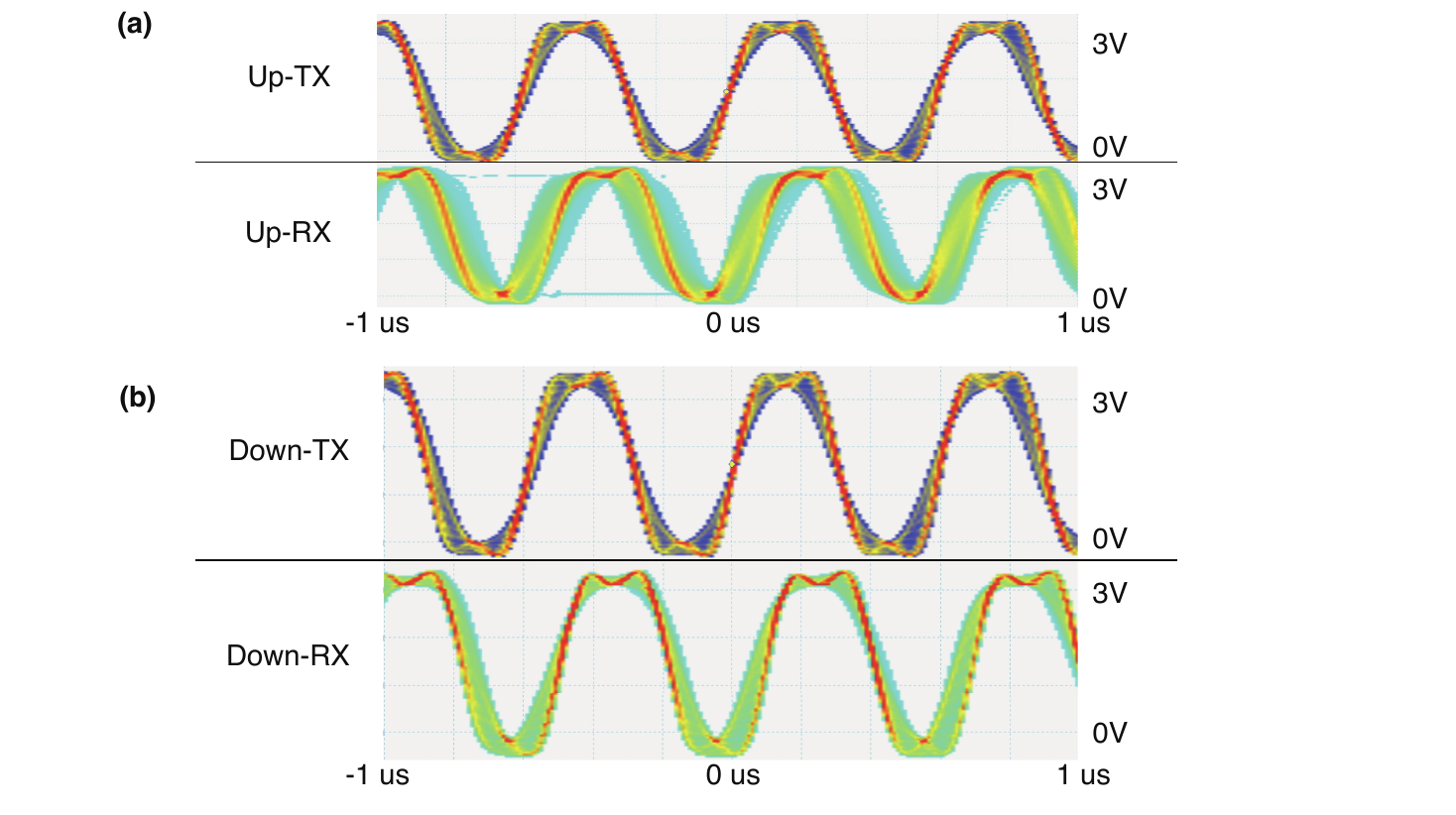}
      \end{tabular}
          \caption{Superimposed signal waveform transitions of magnetic field communication at 1695~kbps. (a)~Uplink communication waveforms at Up-TX and Up-RX in Fig.~\ref{fig:glasses}~(c). (b)~Downlink communication waveforms at Down-TX and Down-RX in Fig.~\ref{fig:glasses}~(c).} %

  \label{fig:waveform}
  \end{center}
\end{figure}

Next, to measure the achievable communication speed of magnetic-field communication, we employed the ST25R3911B NFC reader IC on the primary side of the same coil used for measuring power transfer efficiency.
This chip integrates a modulator and demodulator, modulating the \MHz{13.56} carrier from a baseband communication signal at its input.
As shown in \fref{fig:glasses}~(c), the microcontroller transmits the downlink baseband signal to the NFC reader IC, and the uplink signal is received at the NFC chip.
On the secondary side, an N-channel MOSFET driven by a microcontroller is connected for uplink load modulation. Together, a full-wave rectifier based on the PMEG2005BELD is followed by an LT1715 comparator to recover the downlink signal.
\fref{fig:waveform} shows a large number of sampled signal waveform traces superimposed at a communication speed of \kbps{1695}.
\fref{fig:waveform}~(a) shows the uplink communication waveforms, where the upper trace corresponds to Up-TX and the lower trace to Up-RX in Fig.~\ref{fig:glasses}~(c).
\fref{fig:waveform}~(b) shows the downlink communication waveforms, where the upper trace corresponds to Down-TX and the lower trace to Down-RX in Fig.~\ref{fig:glasses}~(c).
The transmitted and received waveforms match exactly, and no communication errors were observed in a one-minute measurement frame.
Consequently, the proposed magnetic-field communication achieved 1695~kbps, which exceeds the approximately 1~Mbps required for the smart-glass workloads considered in this work.

\subsection{Power Consumption for Communication}
\label{subsec:commpower:magnetic}
\begin{figure}[t]
  \begin{center}
      \begin{tabular}{c}
          \centering
          \includegraphics[width=0.8\linewidth]{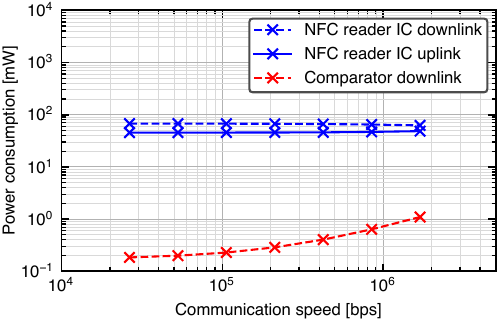}
      \end{tabular}
  \caption{Power consumption of the communication circuit depending on the speed.}%
 \label{fig:commpower:coilbobin}
  \end{center}
\end{figure}

To investigate the relationship between the communication speed and the power consumption of magnetic-field communication, we measured the power consumed by the NFC reader IC and the comparator.
To isolate the power overhead incurred over conventional wired communication, the microcontroller itself and the gate-drive power of the load modulator were excluded from the measurement, and only the power consumed by the NFC reader IC and the comparator was recorded.
The output impedance of the NFC reader IC's driver is adjustable; we set it to the highest value under which the comparator could still recover the original signal waveform at \kbps{1695}.
\fref{fig:commpower:coilbobin} shows the resulting power consumption as a function of the communication speed.

The blue curves in \fref{fig:commpower:coilbobin} show the power consumed by the NFC reader IC on the primary-coil side, where the solid curve corresponds to the uplink and the dashed curve to the downlink, and the red curve shows the comparator power on the secondary-coil side.
The primary-side NFC reader IC power remains approximately constant across the tested speeds for both the uplink and the downlink.
This behavior arises because the total time during which the carrier is generated is independent of the communication speed.
The NFC reader IC consumes less power on the uplink because a higher carrier output impedance was still sufficient for reliable uplink reception.
The secondary-side comparator power, in contrast, increases with the communication speed.
This trend arises because the comparator charges and discharges the input capacitance of the microcontroller pin at each logic-level transition of the signal, so a higher communication speed produces more transitions per unit time.
On the secondary side, the uplink power consumption reduces to the microcontroller output-pin power that drives the N-channel MOSFET of the load modulator; because this power is also required whenever the microcontroller communicates with any other chip over a wired link, it is excluded from the measurement.

\section{Safety Evaluation}
\label{sec:safety}
\subsection{Specific Absorption Rate Simulation}

\begin{figure}[t]
  \begin{center}
      \begin{tabular}{c}
          \centering
          \includegraphics[width=0.75\linewidth]{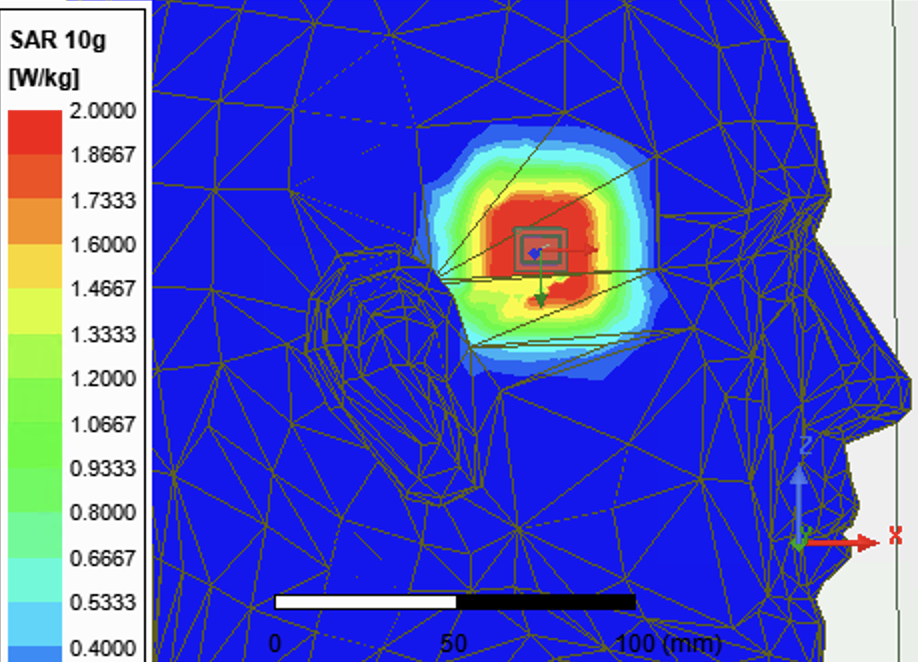}
      \end{tabular}
  \caption{Distribution of the 10-g-averaged local SAR in the head model when 48.2~W is delivered to the load, at which the general-public basic restriction of \SI{2}{W/kg} is reached.}
  \label{fig:power:sar}
  \end{center}
\end{figure}

We performed the SAR simulation using ANSYS HFSS 2020 R2.
The coil was terminated at its optimal load.
Because the coils transfer power primarily through the magnetic field induced by the driving current, a current source was placed on the source side.
A human head model was positioned at \mm{0.8} from the coil assembly, representing the worst-case user--coil separation, with the plastic frame contacting the human head.
The head-model mesh distributed with HFSS was used, with the tissue modeled as wet skin having conductivity \SI{0.384}{S/m}, relative permittivity $177.13$, and $\tan\delta = 2.88$~\cite{Mohanarangam2019-kp}.
We evaluated the 10-g-averaged local SAR in the head and determined the maximum transferable power from the basic restrictions of \SI{2}{W/kg} for general public exposure and \SI{10}{W/kg} for occupational exposure.

The simulation, shown in \fref{fig:power:sar}, indicates that the general-public basic restriction of \SI{2}{W/kg} is reached only at a source current of \A{1.43}, corresponding to \W{48.2} delivered to the load.
The occupational restriction of \SI{10}{W/kg} is reached at \A{3.20}, corresponding to \W{241} at the load.
Therefore, the SAR restrictions impose no practical constraint on the power delivered through the hinge coupling in this application. %

\subsection{Temperature Measurement}

The energy dissipated during wireless power transfer is released as heat, and elevated coil-region temperatures can pose a burn hazard on skin contact.
In this section, we determine the maximum deliverable power from the perspective of thermal safety.
Assuming a molded-plastic smart-glasses frame, the IEC 62368-1 standard for consumer electronics requires that surfaces contacted with the skin for less than ten seconds remain below \SI{77}{\degreeCelsius}, while surfaces contacted for less than 1 minute remain below \SI{60}{\degreeCelsius}~\cite{Unknown2023-yd}.
During typical wear, only the nose pads and the temple tips are in continuous skin contact; the rim-temple junction that houses the coils does not touch the skin, so the long-contact limit is not applicable here.
Transient contact with the coil region is nevertheless possible when the user folds the glasses, so the design must keep the coil-region surface below the limit of \SI{77}{\degreeCelsius} for a contact of less than 10 seconds.
Taking the conventional worst-case ambient temperature of \SI{40}{\degreeCelsius} as the baseline, the maximum permissible temperature rise on the coil surface is \SI{37}{\degreeCelsius}.

We measured the temperature rise of the coil during wireless power transfer.
The same measurement setup as the DC-to-DC power transfer efficiency measurement was used, using the load with the best DC-to-DC efficiency.
The surface temperature of the coil was recorded with a FLIR E60 infrared thermography camera.
The device was then left at room temperature \SI{25}{\degreeCelsius} for five minutes, after which power was applied for another five minutes until the surface temperature reached steady state.
The supply voltage was adjusted so that the load received the target power.

  \begin{figure}[t]
    \centering
    \includegraphics[width=\linewidth]{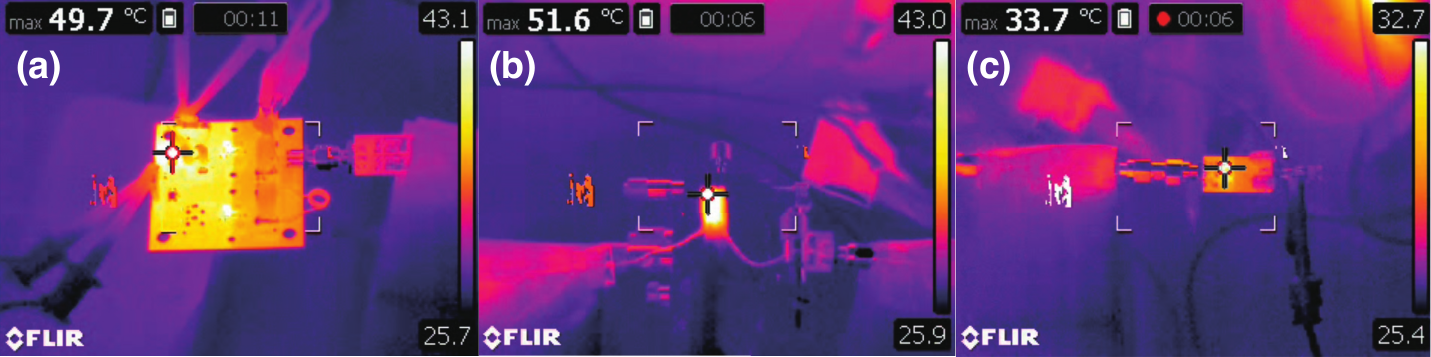}
    \caption{The thermograph image of the (a) inverter, (b) coil, and (c) rectifier when 1~W is consumed at the load.}
    \label{fig:power:heating_thermograph}
  \end{figure}

\begin{table}[t]
  \centering
  \caption{Temperature rise of wireless power transfer components measured at \SI{25}{\degreeCelsius} room temperature.}
  \label{tab:power:tempchange}
  \begin{tabular}{c|ccc}
  \hline
    Power at load & Inverter board & Coil  & Rectifier \\ \hline
    100 mW        & \SI{21.6}{\degreeCelsius}         & \SI{5.4}{\degreeCelsius} & \SI{2.7}{\degreeCelsius}    \\
    1000 mW       & \SI{24.7}{\degreeCelsius}         & \SI{26.6}{\degreeCelsius} & \SI{8.7}{\degreeCelsius}   \\ \hline

  \end{tabular}
\end{table}

\tref{tab:power:tempchange} summarizes the temperature of the inverter board, coil, and the rectifier when the load consumes \mW{100} and \mW{1000}.
The corresponding thermograph image after reaching a steady temperature is shown in \fref{fig:power:heating_thermograph} for the (a) inverter, (b) coil, and (c) rectifier.
The largest temperature rise was \C{21.6} at a load of \mW{100} at the inverter board, and \C{26.6} at \mW{1000} at the coil.
We can see that the temperature rise stays within the limit of \SI{37}{\degreeCelsius} for every component.

\section{Limitations}
We demonstrated that the proposed coil supports both wireless power transfer and communication over the same 13.56~MHz channel; however, a front-end that performs the two functions concurrently has not been implemented in this work, and the power transfer and communication experiments were therefore conducted separately.
There are two ways for simultaneous operation: modulating the power carrier to overlay data on the link, as in conventional NFC, and time-multiplexing the two functions by actively switching between the power and communication circuits.
Co-delivery schemes that isolate the power and data channels, such as~\cite{Iqbal2024-vo}, could also mitigate interference between the two functions.

Using off-the-shelf NFC circuitry, we recovered uplink and downlink signals at \kbps{1695}, exceeding the approximately \Mbps{1} target considered in this work, with no observed errors during a one-minute measurement.
These results establish practical circuit-level communication feasibility, but do not provide a statistical characterization of link reliability through bit-error-rate measurements.

Removing the hinge wiring is expected to ease waterproof sealing and improve the mechanical durability of the hinge; however, these benefits were not experimentally validated with the measurement fixture used in this work. Evaluating in a fully integrated frame is future work.

\section{Conclusion}

This work removes the need to route wires through the hinge of a smart glass by placing inductively coupled coils adjacent to the hinge, wirelessly bridging both power and communication between the two frames.
The prototype attains an AC-to-AC efficiency of 87\% and a DC-to-DC efficiency of 66\%, and combined SAR and coil-heating measurements confirm that at least \W{1} can be delivered safely to the receiver.
When the same link is operated for communication, an NFC reader IC sustains a data rate of \kbps{1695}, comfortably covering audio-class payloads.
Evaluated individually, these results meet the power and throughput demands of the sensors, displays, and speakers in a smart glass.
Removing the hinge wiring is expected to relax the constraints that the wiring imposes on industrial aesthetics, waterproofing, and mechanical durability.
Further extending the communication bandwidth offers a path toward broader applications such as video transmission over the hinge link.

\bibliographystyle{IEEEtran}
\bibliography{paperpile_manual}

\begin{IEEEbiography}[{\includegraphics[width=1in,height=1.25in,clip,keepaspectratio]{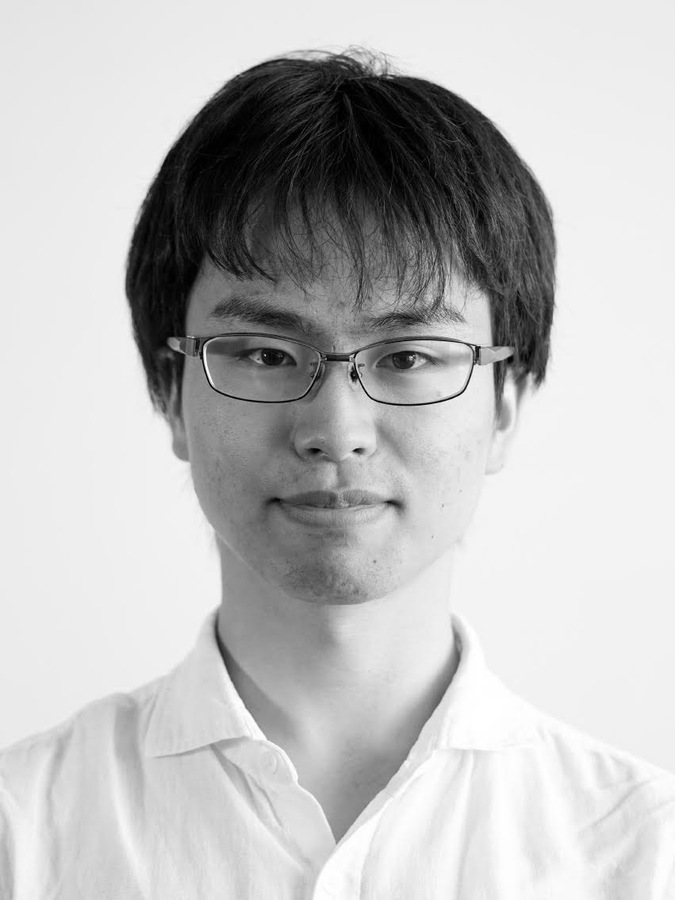}}]{Ken Takaki} received the B.E. degree and Ph.D. degree in Electrical and Electronic Engineering from The University of Tokyo, Tokyo, Japan, in 2019 and 2024, respectively.

He is currently a Project Assistant Professor with the Graduate School of Engineering, The University of Tokyo. His research interest includes improving the lives of people with hearing impairments. He is exploring new approaches for wearable devices, bone conduction, and speech processing.
\end{IEEEbiography}

\begin{IEEEbiography}[{\includegraphics[width=1in,height=1.25in,clip,keepaspectratio]{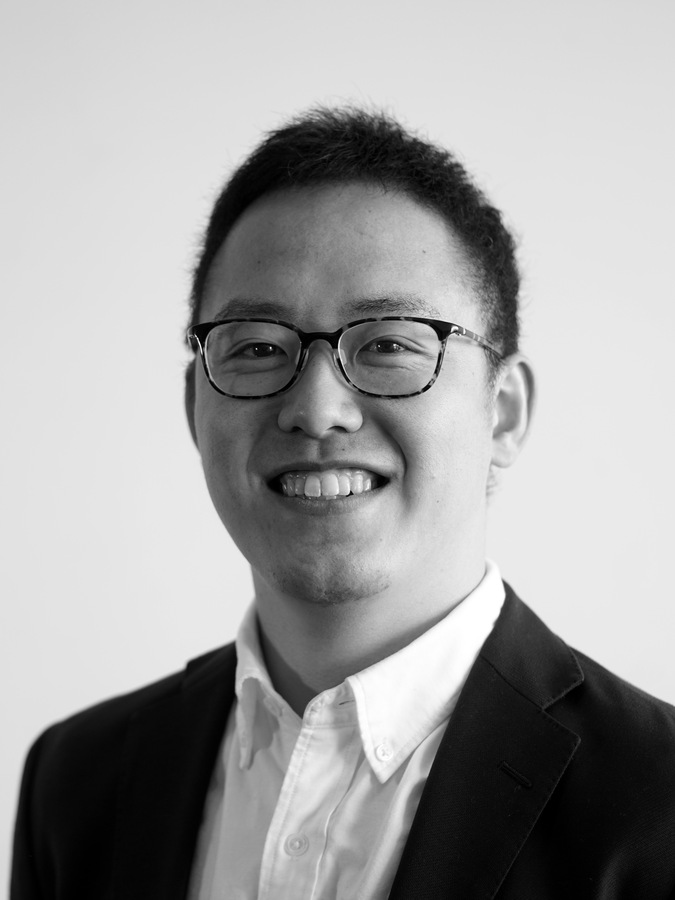}}]{Takuya Sasatani} (M’16) received the B.E. degree in Electrical and Electronic Engineering and the Ph.D. degree in Information Science and Technology from The University of Tokyo, Tokyo, Japan, in 2016 and 2021, respectively.

In 2017, he was a Lab Associate Researcher at Disney Research, Pittsburgh, PA, USA, and from 2022 to 2023, he served as a Postdoctoral Scholar and Visiting Assistant Project Scientist with the Department of Neurology at the University of California, Los Angeles, CA, USA. He is currently an Assistant Professor in the Department of Electrical Engineering and Information Systems at The University of Tokyo.
His research interests include wireless technologies, sensor systems, and neural engineering. In 2023, Dr. Sasatani was listed in Forbes 30 Under 30 Asia, and in 2021, he received the 11th JSPS Ikushi Prize. He is a member of ACM, IEICE, and IPSJ.
\end{IEEEbiography}

\begin{IEEEbiography}[{\includegraphics[width=1in,height=1.25in,clip,keepaspectratio]{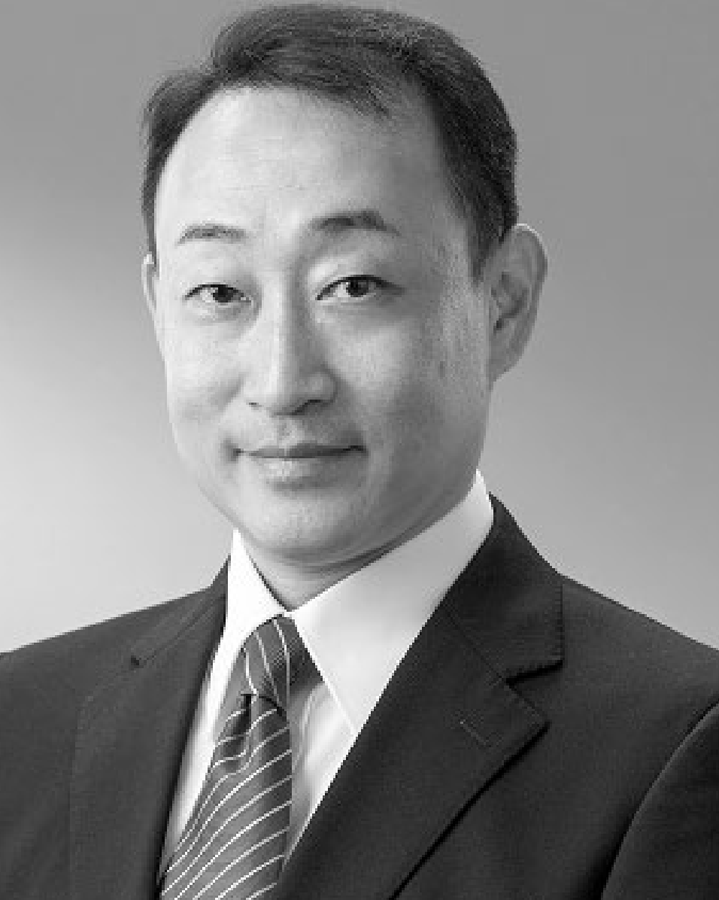}}]{Takeshi Naemura} (M’01) received the Ph.D.
degree in electrical engineering from The University of Tokyo, Japan, in 1997. He was a Visiting Assistant Professor in computer science with Stanford University, USA, supported by the ``Japan
Society for Promotion of Science (JSPS) Postdoctoral Fellowships for Research Abroad,'' from 2000 to 2002.

He is currently a Professor at the Graduate School of Engineering, The University of Tokyo, Tokyo, Japan. His current research interests include virtual reality and human interface. He is a member of the ITE, IEICE, and ACM.

\end{IEEEbiography}

\begin{IEEEbiography}[{\includegraphics[width=1in,height=1.25in,clip,keepaspectratio]{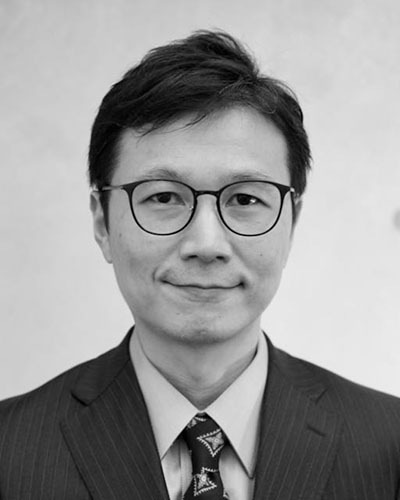}}]{Yoshihiro Kawahara} (M’02) received the B.E., M.E., and Ph.D. degrees in information communication engineering from The University of Tokyo in 2000, 2002, and 2005.

He joined The University of Tokyo in 2005 and is Professor of Electrical Engineering and Information Systems. His research spans energy-harvesting IoT devices, wireless power transfer, printable electronics, and ubiquitous computing. He was a Visiting Assistant Professor at Georgia Institute of Technology and the MIT Media Lab in 2011–2012. Dr. Kawahara received the Japan Society for the Promotion of Science Prize in 2019 and the 2024 MEXT Commendation for Science and Technology (Science and Technology Award, Research Category).
\end{IEEEbiography}

\end{document}